\documentclass[aps,twocolumn,pra,showpacs,floatfix]{revtex4-2}
\usepackage{epsfig}
\usepackage{graphicx}
\usepackage{dcolumn}
\usepackage{amssymb,amsmath}
\usepackage{mathrsfs}
\usepackage{array}

\newcommand\clearrow{\gdef\rowmac{}}
\clearrow

\begin{document}

\title{
Photon spectra and  emission rates in electronic-bridge-assisted decay of the nuclear isomeric state in the $^{229}$Th$^{+}$  ion.}

\author{V. A. Dzuba and V. V. Flambaum}

\affiliation{School of Physics, University of New South Wales, Sydney 2052, Australia}

\begin{abstract}

We calculate emission rates for the individual spectral lines accompanying electronic-bridge decay of the low-energy nuclear isomer in \(^{229}\mathrm{Th}^{+}\). Coupling to the atomic electrons strongly accelerates the nuclear decay and produces a characteristic photon spectrum. Using the recently measured isomer half-life to constrain atomic many-body calculations, we determine photon energies and relative emission rates for the most plausible decay scenarios. The predicted rates identify the strongest signals for photon-detection experiments. Measurements of these lines would provide a direct test of the electronic-bridge mechanism and help identify the electronic state responsible for the enhanced decay.

\end{abstract}

\maketitle

\section{Introduction}

The nucleus of $^{229}\mathrm{Th}$ has a unique feature: a low-lying isomeric state~\cite{Th1} that can decay to the nuclear ground state via an M1 transition. This transition has been proposed as the basis for a nuclear clock~\cite{Th2}, with a potential relative precision of $\sim 10^{-19}-10^{-20}$~\cite{Kuzmich,ThV}. The thorium nuclear clock is also expected to provide high sensitivity to possible variations of fundamental physical constants, violations of fundamental symmetries, and low-mass scalar and pseudoscalar (axion)  dark matter fields~\cite{Flambaum,Flambaum2016,Stadnik,Perez}.

The energy of the nuclear transition has been measured to be $\hbar\omega_N = 8.355733(2){\rm stat}(10){\rm sys}$~eV (67393.33 cm$^{-1}$), and its frequency has been measured to be 2,020,407,384,335(2) kHz~\cite{Th-wn,Th-wn1} for $^{229}\mathrm{Th}$ embedded in solid-state hosts. Higher accuracy is expected to be achievable with nuclear clocks based on trapped ions~\cite{Kuzmich,ThV}.

Electrons play an important role in nuclear transitions. In particular, the nuclear transition frequency depends on the electronic configuration~\cite{the1,the2}. Both nuclear excitation and decay rates can be strongly enhanced through the so-called electronic-bridge (EB) process (see, e.g., Refs.~\cite{Tkalya1,Tkalya2,EB1,EB2,EB3,EB4,EB5,EB6,EB7,Thii,Thiii}).

The EB process in Th$^+$ exhibits several remarkable features. The high density of electronic states makes it probable to have near-resonant situations in which an electronic transition frequency is close to the nuclear transition frequency. Such resonances can strongly enhance the EB process in both nuclear excitation and nuclear decay. In the latter case, the nuclear decay is accompanied by photon emission. Knowledge of the emitted-photon spectrum  and their radiation rates is therefore important for assessing the possibility of detecting the EB process through photon detection. However, calculating this spectrum  and radiation rates  was not possible in Ref.~\cite{Thii}. The difficulty arises because the resonant conditions involve high density spectrum  of highly excited electronic states, making it difficult to establish reliable correspondences between the calculated states and experimentally identified electron levels. 
The calculations in Ref.~\cite{Thii} were therefore performed under dozens of different assumptions, resulting in the total decay rates that varied over several orders of magnitude.

The recently measured lifetime of the nuclear isomer in the $^{229}$Th$^+$ ion~\cite{tau} provides an opportunity to discriminate between the different scenarios considered in Ref.~\cite{Thii} and to identify those consistent with the new experimental data. We have identified six such scenarios. In the present work, we calculate the corresponding spectra of emitted photons and their radiation probabilities, produced by the nuclear decay.

\section{Calculations for the electronic bridge processes} 

\label{s:EB}

\begin{figure}[tb]
	\epsfig{figure=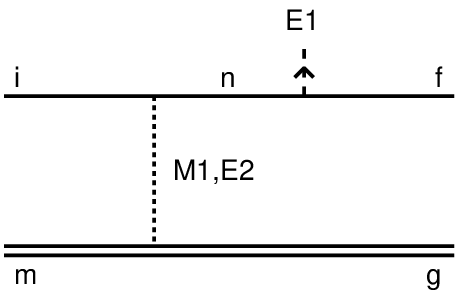,scale=0.6}
	\caption{Electronic bridge contribution to the decay rate of the isomeric nuclear state $m$. Index $i$ stands for the initial atomic state, $n$ stands for intermediate states, $f$ stands for final odd-parity states. }
	\label{f:decay}
\end{figure}
 The rate of a spontaneous transition via electronic bridge process is given by  (see diagram on Fig.~\ref{f:decay}) \cite{EB1}
 \begin{equation}\label{e:geb}
  W_{if} = %\frac{4}{9} 
  \sum_k \frac{4}{3(2k+1)}\left(\frac{\omega_f}{c}\right)^3 \frac{|\langle I_g||M_k||I_m \rangle|^2}{(2I_m+1)(2J_i+1)}G_{if}^{(k)}.
 \end{equation}
 We assume that the ion is initially in the electronic state $i$, which is taken to be the ground state in the present work, while the nucleus is in its excited state $m$. 
 Since index $i$ is fixed  throughout, we omit it in following equations for simplicity.
 The nuclear transition from $m$ to the ground state $g$ excites the electronic system through the hyperfine interaction, coupling it to virtual intermediate states $n$. 
 These intermediate states subsequently decay to lower electronic states $f$, emitting photons with energies
\begin{equation}\label{e:wf}
\hbar\omega_f = \hbar\omega_N + \epsilon_i - \epsilon_f.
\end{equation}
Here $\hbar\omega_N$ = 67393.33~cm$^{-1}$~\cite{Th-wn} is the energy of the nuclear transition,  $\epsilon_i$ and $\epsilon_f$ are the energies of the initial and final electronic states ($\epsilon_i =0$ in this work).
Note that all quantities on the right-hand side of Eq.~(\ref{e:wf}) are known experimentally to very high precision. Therefore, the frequency of the emitted photon is determined with the same high accuracy. These frequencies do not depend on the assumptions made in calculating the decay rates, such as the assignment of a theoretical state to the experimentally observed resonant state. In contrast, the calculated decay rates depend strongly on these assumptions, as discussed below.

The total decay rate is obtained by summing the contributions over all final electronic states $f$.
   
Factor $G_{f}$ depends on electrons only. It corresponds to upper line of Fig.~\ref{f:decay}. 
It can be written as
\begin{equation}\label{e:g2a}
G_{f}^{(k)} = \left[ \sum_n \frac{1}{2J_n+1}\frac{\langle f || D || n\rangle \langle n||T_k|| i \rangle}{\hbar\omega_{ni} - \hbar\omega_N}\right]^2.
%G_{f}^{(k)} = \sum_n \frac{1}{2J_n+1}\left[\frac{\langle f || D || n\rangle \langle n||T_k|| i \rangle}{\hbar\omega_{ni} - \hbar\omega_N}\right]^2.
\end{equation}
Here $T_k$ is the electron part of the hyperfine interaction operator (magnetic dipole (M1) for $k=1$ and electric quadrupole (E2) for $k=2$),
$D$ is the electric dipole operator (E1), $\hbar\omega_{ni} = \epsilon_n - \epsilon_i$. 
%States $n$ and $s$ are chosen to get close to a resonance, $\epsilon_n-\epsilon_s \equiv \omega_{ns} \approx \omega_N$.

It is convenient to present the results in terms of dimensionless ratios $\beta$ of EB  transition rates to the nuclear transition rates~\cite{Thii}
\begin{equation}\label{e:beta}
\beta^{M1}=\Gamma^{(1)}_{\rm EB}/\Gamma_N(M1), \ \  \beta^{E2}=\Gamma^{(2)}_{\rm EB}/\Gamma_N(E2).
\end{equation}
%Here $\Gamma^{(k)}$ is given by (\ref{e:geb}) ($\Gamma^{(k)} \equiv W_{ab}$). 
Both parameters, $\beta^{M1}$ and $\beta^{E2}$ can be expressed via $G_{if}$, (Eq.~(\ref{e:g2a}))~\cite{EB4}
\begin{eqnarray}\label{e:beta1}
&&\beta^{M1}_f= \left(\frac{\omega_f}{\omega_N}\right)^3\frac{G_f^{(1)}}{3(2J_i+1)}, \\ 
\label{e:beta2}
&&\beta^{E2}_f= \left(\frac{\omega_f}{\omega_N}\right)^3\frac{4G_f^{(2)}}{k_N^2(2J_i+1)},
\end{eqnarray}
where $k_N = \omega_N/c$.

The $M1$ and $E2$ contributions can be combined into one effective parameter $\tilde \beta$ using the known ratio of the widths of the nuclear $M1$ and $E2$ transitions, $\gamma = \Gamma_{\gamma}(E2)/\Gamma_{\gamma}(M1) = 6.9 \times 10^{-10}$, \cite{EB4}.
Then $\tilde \beta = \beta_{M1}(1+\rho)$, where $\rho = \gamma \beta_{E2}/\beta_{M1}$.

Total decay rate $R$ due to EB is given by the sum over all possible final electronic states
\begin{equation}\label{e:R}
R=\sum_f \tilde \beta_f.
\end{equation}
Then the total width of the nuclear excited state in Th~II is related to the width of this state in bare nucleus by
\begin{equation}\label{e:G}
\Gamma_{\rm total} = \Gamma_N (1+R).
\end{equation}
or for lifetimes 
\begin{equation}\label{e:tau}
\tau_{\rm total} = \frac{\tau_{\rm vacuum}}{(1+R)}.
\end{equation}
The same relation applies for half-lives $\tau_{1/2}$.

The sum in Eq.~(\ref{e:g2a}) over the intermediate states $n$  may include a term with energy $E_n = 67378.61$ cm$^{-1}$~\cite{Thspectra}.
This energy is close to the energy of nuclear excitation resulting in a very small energy denominator:
 %which results in a small energy denominator in  EB amplitude induced by magnetic dipole or electric quadrupole interaction with the nucleus: 
 $\Delta = E_n - \hbar\omega_N = -14.73$ cm$^{-1}$.
Very little is known about this state, only energy and a range of possible values of the total angular momentum ($J_n$=3/2, 5/2 or 7/2). 
On the other hand, to perform reliable calculations, one has to know which calculated state corresponds to the resonant experimental state.
In our previous work~\cite{Thii} we performed calculations of $R$ under 36 different realistic assumptions. The values of $R$ range by several orders of magnitude.

In the present work we discriminate these results using recent experimental data on the lifetime of the nuclear isomeric state in Th II~\cite{tau}.
According to this work $\tau_{1/2}(\rm Th~II) = 0.46(8)$~s. 
This can be used to determine experimental enhancement factor $R$ via
\begin{equation}\label{e:Rexp}
R = \frac{\tau_{1/2}({\rm vacuum})} {\tau_{1/2}({\rm Th~II})} - 1.
\end{equation}
The half-life of bare nucleus in its isomeric state ($\tau_{1/2}({\rm vacuum})$) was never measured directly. However, there are many measurements in
different conditions where the effect of environment is either small or can be included~\cite{t1,t2,t3,CaF2,ThIVtau}. For example, the measurements in the CaF$_2$ 
crystal corrected by crystal refraction index give for vacuum half-life $\tau_{1/2}$ = 1,740 $\pm$ 50~s~\cite{CaF2}. 
On the other hand, the half-life of the nuclear isomeric state in Th~IV is $\tau_{1/2}(\rm Th~IV) = 1400^{+600}_{-300}$~s~\cite{ThIVtau}. 
The EB effect is expected to play a negligible role in Th~IV due to the absence of resonant contributions. We therefore assume that the entire difference between the half-lives of Th~IV and Th~II is due to the EB effect in Th~II. We further assume that other differences between the two ionic environments do not produce a significant change in the nuclear decay rate. Under these assumptions, we obtain
\begin{eqnarray}
&& R = 3.78(67) \times 10^3,   \  \  {\rm the \ case \ of \ CaF_2}; \label{e:CaF}\\
&& R = 3.04^{+1.41}_{-0.84} \times 10^3,   \  \  {\rm the \ case \ of \ Th~V}. \label{e:ThV}
\end{eqnarray}
We stress that these are two independent estimates, not two direct measurements of the bare-nucleus half-life.

The one-sigma interval ($\pm 1\sigma$) for the value of $R$ obtained from Eq.~(\ref{e:CaF}) ranges from $R=3.11\times 10^3$ to $R=4.45\times 10^3$. None of the values of $R$ calculated in Ref.~\cite{Thii} falls within this interval. However, the theoretical calculations also have uncertainties, which may reach several tens of per cent.

If we instead consider the two-sigma interval ($\pm 2\sigma$), corresponding to an experimental range of $R=2.44\times 10^3$ to $R=5.12\times 10^3$, we find five values of $R$ calculated in Ref.~\cite{Thii} within this range. We stress that the two-sigma interval is being used as a selection
criterion, not as a claim that the theoretical values agree with the experiment at a 95\% confidence level since theoretical uncertainties in calculation of $R$ also
play a role.

Including the range of $R$ obtained from Eq.~(\ref{e:ThV}) brings one additional calculated value from Ref.~\cite{Thii} into new range. All six cases are presented in Table~\ref{t:R}. 
We stress that, in each case, the calculated energy $E_N$ was adjusted to reproduce the experimentally observed resonance energy. 
This ensures that the energy denominator in the calculation is determined by experimental energies, while theoretical wave functions are used to calculate the matrix elements.

The table also presents the results of the present work, $R_{AB}$ and $R_A$. The factor $R_A$ was calculated using only magnetic-dipole hyperfine matrix elements, whereas $R_{AB}$ was calculated using both magnetic-dipole and electric-quadrupole hyperfine matrix elements. Experimental energies were used in both calculations, and the summation was restricted to states for which experimental data were available. 
The calculation of $R$ in Ref.~\cite{Thii}, in contrast, used theoretical energies and included only magnetic-dipole hyperfine matrix elements. The summation in that work extended over a much larger set of states to ensure its saturation.

The data clearly demonstrate that the inclusion of electric-quadrupole hyperfine matrix elements and the use of experimental energies have a significant impact on the enhancement factor $R$, probably leading to more accurate results. The improved accuracy of the present work is motivated by the availability of experimental lifetime data (see above). In our previous work, we made less accurate estimates, but considered a much wider range of candidate resonant states.

%There are five values of $R$ calculated in \cite{Thii} which fall into this interval (see Table~`\ref{t:R} and Table II of \cite{Thii}):
  \begin{table} 
\caption{\label{t:R} 
Candidate calculated states considered for identification with
the experimentally observed resonant
experimental energy $E_{\rm expt.} = 67378.61 \ {\rm cm}^{-1}$ and corresponding factors $R$ (see text for comments).}
\begin{ruledtabular}
\begin{tabular}{cccccc}
$J_n$ & $N$ & $E_N({\rm cm}^{-1})$ & $R_{AB}$ & $R_{A}$ & $R$~\cite{Thii} \\
\hline
3/2 &  73 &   69131 & 4378 & 2579 &   2580  \\
3/2 &  78 &   70221 & 4660 & 4288 &   4882  \\
    &     &         &      &      &    \\
5/2 &  82 &   69006 & 2575 & 2167 &   2752  \\
5/2 &  85 &   69352 & 3104 & 2638 &   2837  \\
5/2 &  89 &   69974 & 2641 & 2490 &   4665  \\
5/2 &  94 &   70924 & 2544 & 2041 &   2296  \\

%3/2 &  73 &   69131 &    $2.580 \times 10^3$ \\
%3/2 &  78 &   70221 &    $4.882 \times 10^3$ \\
 %     &       &               &  \\
%5/2 &  82 &   69006 &    $2.752 \times 10^3$ \\
%5/2 &  85 &   69352 &    $2.837 \times 10^3$ \\
%5/2 &  89 &   69974 &    $4.665 \times 10^3$ \\
%5/2 &  94 &   70924 &    $2.296 \times 10^3$ \\
\end{tabular}			
\end{ruledtabular}
\end{table}

In our previous work~\cite{Thii}, we did not consider states with $J_n=7/2$ because they are connected to the ground state, which has $J=3/2$, only through the relatively weak electric-quadrupole hyperfine interaction (see Fig.~\ref{f:decay}). In the present work, motivated by the experimentally determined range of the enhancement factor $R$, we performed calculations for a range of intermediate states with $J_n=7/2$ to investigate whether assigning any of these states to the experimentally observed resonant state at $E_{\rm expt.}=67378.61\ {\rm cm}^{-1}$ could yield enhancement factors within the experimental interval.

We find that the largest values of $R$ are obtained for two states where the values of $R$ reach about 200 and 300.
These are well below the lower experimental limit of 2200 (see Eqs.~(\ref{e:CaF}) and (\ref{e:ThV})). 
This indicates that the considered \(J_n=7/2\) states cannot explain the observed enhancement of the decay rate.
This implies that the experimentally observed resonant state at $E_{\rm expt.}=67378.61\ {\rm cm}^{-1}$ is most likely to have $J_n=3/2$ or $5/2$.

\section{Decay rates and spectrum of emitted photons.}

 \begin{table} 
\caption{\label{t:phot32}
The spectrum of emitted photons in the EB-assisted decay of nuclear isomeric state
while ion is in its ground state $6d7s^2 \ ^2$D$_{3/2}$ at $E=0$~cm$^{-1}$.
The frequency of the photon is determined by final state via $\hbar\omega_{\rm ph} =
\hbar\omega_N - E_f$, where    $\hbar\omega_N = 67393.33$~cm$^{-1}$ is the nuclear transition energy. 
The data were obtained under assumption that electronic resonant state at $E=67378.61 \ {\rm cm}^{-1}$ corresponds to the calculated states with $J_n=3/2$ and state numbers 73 and 78 (see Table~\ref{t:R}).
Relative radiation rates  are given by the rate coefficients $\tilde\beta_f$.}
\begin{ruledtabular}
\begin{tabular}{rll c rr rr}
\multicolumn{5}{c}{Final state}&
\multicolumn{3}{c}{Emitted photon}\\
& Configuration             & &$J_f$& \multicolumn{1}{c}{$E_f$} & $\hbar\omega_{\rm ph}$  &
\multicolumn{2}{c}{$\tilde\beta_f(N)$} \\
        &            & &   & [cm$^{-1}$] & [cm$^{-1}$] & $73$ & $78$ \\
\hline
  1 & 5f.6d.(3D*).7s     &  4D*  & 1/2  &   11725.43 &   55667.91 &  121 &   79  \\
  2 & 5f.6d.(3D*).7s     &  *    & 1/2  &   14101.80 &   53291.54 &  103 &    6  \\
  3 & 6d.7s.(3D).7p      &  *    & 1/2  &   26626.48 &   40766.86 &  305 &  247  \\
  4 & 5f.(2F*).6d2.(3F)  &  *    & 1/2  &   30564.57 &   36828.76 &  289 &  147  \\
  5 & 7s2.7p             &  *    & 1/2  &   31625.68 &   35767.66 &  164 &  135  \\
  6 & 5f.(2F*).6d2.(1G)  &  2P*  & 1/2  &   37130.34 &   30263.00 &  117 &    4  \\
  7 & 5f.6d.(3D*).7s     &  2D*  & 3/2  &   15710.84 &   51682.49 &   59 &   61  \\
  8 & 5f.(2F*).6d2.(3F)  &  *    & 3/2  &   18214.43 &   49178.91 &   23 &  146  \\
  9 & 5f.(2F*).6d2.(3F)  &  *    & 3/2  &   19050.83 &   48342.51 &   80 &  107  \\
 10 & 5f.6d.(1P*).7s     &  *    & 3/2  &   21131.80 &   46261.54 &   12 &  326  \\
 11 & 6d.7s.(3D).7p      &  *    & 3/2  &   23372.58 &   44020.75 &    9 &  119  \\
 12 & 5f.(2F*).6d2.(3F)  &  4P*  & 3/2  &   24132.04 &   43261.30 &   83 &   77  \\
 13 & 5f.(2F*).6d2.(3F)  &  *    & 3/2  &   26965.20 &   40428.13 &  122 &   25  \\
 14 & 5f.(2F*).6d2.(1D)  &  *    & 3/2  &   27403.17 &   39990.17 &  126 &    3  \\
 15 & 6d.7s.(3D).7p      &  *    & 3/2  &   31353.13 &   36040.21 &   32 &   99  \\
 16 & 5f.(2F*).6d2.(3F)  &  *    & 3/2  &   31928.71 &   35464.62 &  221 &   17  \\
 17 & 5f.(2F*).6d2.(1D)  &  *    & 3/2  &   33843.04 &   33550.30 &    1 & 1406  \\
 18 & 5f.6d.(3D*).7s     &  *    & 5/2  &   16033.15 &   51360.19 &   90 &   17  \\
 19 & 5f.(2F*).6d2.(3F)  &  *    & 5/2  &   17983.38 &   49409.95 &   50 &  157  \\
 20 & 5f.6d.(3D*).7s     &  *    & 5/2  &   19248.27 &   48145.07 &   19 &  275  \\
 21 & 5f.(2F*).6d2.(3F)  &  *    & 5/2  &   20686.15 &   46707.19 &   28 &   82  \\
 22 & 6d.7s.(3D).7p      &  *    & 5/2  &   24873.98 &   42519.35 &  104 &   78  \\
 23 & 5f.(2F*).6d2.(3P)  &  *    & 5/2  &   26424.47 &   40968.86 &   32 &   76  \\
 24 & 5f.(2F*).6d2.(3F)  &  *    & 5/2  &   28923.20 &   38470.13 &  256 &    5  \\
 25 & 5f.(2F*).6d2.(1D)  &  *    & 5/2  &   29095.46 &   38297.87 &    1 &  156  \\
 26 & 6d2.(3F).7p        &  *    & 5/2  &   30972.16 &   36421.17 &   26 &  130  \\
 27 & 5f.(2F*).6d2.(1D)  &  *    & 5/2  &   32850.06 &   34543.27 &  666 &   55  \\
 28 & 5f.(2F*).6d2.(1S)  &  *    & 5/2  &   33354.79 &   34038.55 &  684 &   60  \\
\end{tabular}			
\end{ruledtabular}
\end{table}

\begin{table*} 
\caption{\label{t:phot52}
The spectrum of emitted photons in the EB-assisted decay of nuclear isomeric state
while ion is in its ground state $6d7s^2 \ ^2$D$_{3/2}$ at $E=0$~cm$^{-1}$.
The frequency of the photon is determined by final state via $\hbar\omega_{\rm ph} =
\hbar\omega_N - E_f$, where    $\hbar\omega_N = 67393.33$~cm$^{-1}$ is the nuclear transition energy. 
The data were obtained under assumption that electronic resonant state at $E=67378.61 \ {\rm cm}^{-1}$ corresponds to one of calculated states with $J_n=5/2$ and states numbers 82, 85, 89 and 94 (see Table~\ref{t:R}.
Relative radiation rates   are given by the rate coefficients $\tilde\beta_f$.}
\begin{ruledtabular}
\begin{tabular}{rll c rr rrrr}
\multicolumn{5}{c}{Final state}&
\multicolumn{5}{c}{Emitted photon}\\
& Configuration             & &$J_f$& \multicolumn{1}{c}{$E_f$} & \multicolumn{1}{c}{$\hbar\omega_{\rm ph}$}  &
\multicolumn{4}{c}{$\tilde\beta_f(N)$} \\
%        &            & &   & [cm$^{-1}$] & [cm$^{-1}$] & $N=82$ & $N=85$ & $N=89$ & $N=94$ \\
        &            & &   & [cm$^{-1}$] & [cm$^{-1}$] & $82$ & $85$ & $89$ & $94$ \\
\hline
  1 & 6d.7s.(3D).7p      &  *    & 3/2  &   23372.58 &   44020.75 &   33 &   29 &   15 &  116 \\
  2 & 5f.(2F*).6d2.(3F)  &  *    & 3/2  &   26965.20 &   40428.13 &   17 &  120 &   18 &   26 \\
  3 & 5f.(2F*).6d2.(1D)  &  *    & 3/2  &   27403.17 &   39990.17 &   27 &  103 &   11 &   58 \\
  4 & 6d.7s.(3D).7p      &  *    & 3/2  &   31353.13 &   36040.21 &   72 &   41 &   39 &   71 \\
  5 & 5f.(2F*).6d2.(1D)  &  *    & 3/2  &   33843.04 &   33550.30 &  136 &  321 &   40 &   94 \\
  6 & 6d.7s.(3D).7p      &  *    & 3/2  &   34986.61 &   32406.73 &   77 &  214 &   51 &  152 \\
  7 & 5f.6d.(3F*).7s     &  4F*  & 5/2  &    7331.49 &   60061.85 &   10 &   12 &  341 &   35 \\
  8 & 5f.6d.(3G*).7s     &  4G*  & 5/2  &    9585.40 &   57807.93 &  105 &   19 &   26 &    6 \\
  9 & 5f.6d.(3D*).7s     &  *    & 5/2  &   16033.15 &   51360.19 &  122 &   60 &   21 &    3 \\
 10 & 5f.6d.(3P*).7s     &  4P*  & 5/2  &   17460.63 &   49932.71 &   42 &   45 &   11 &   55 \\
 11 & 5f.(2F*).6d2.(3F)  &  *    & 5/2  &   17983.38 &   49409.95 &  216 &  137 &   10 &   56 \\
 12 & 5f.(2F*).6d2.(3P)  &  *    & 5/2  &   20120.16 &   47273.18 &  116 &   45 &    9 &  140 \\
 13 & 5f.(2F*).6d2.(3F)  &  *    & 5/2  &   20686.15 &   46707.19 &   11 &    7 &    5 &  137 \\
 14 & 5f.(2F*).6d2.(3F)  &  *    & 5/2  &   28923.20 &   38470.13 &  405 &  159 &   37 &   21 \\
 15 & 5f.(2F*).6d2.(1D)  &  *    & 5/2  &   29095.46 &   38297.87 &  120 &  109 &    9 &   44 \\
 16 & 6d.7s.(3D).7p      &  *    & 5/2  &   31810.55 &   35582.79 &   10 &  102 &   42 &    5 \\
 17 & 5f.(2F*).6d2.(1D)  &  *    & 5/2  &   32850.06 &   34543.27 &   45 &  462 &  179 &   71 \\
 18 & 5f.6d.(3H*).7s     &  4H*  & 7/2  &    6168.36 &   61224.98 &  133 &   15 &   34 &    0 \\
 19 & 5f.6d.(3F*).7s     &  4F*  & 7/2  &    9720.30 &   57673.04 &  152 &  120 &   37 &    4 \\
 20 & 5f.6d.(3G*).7s     &  4G*  & 7/2  &   11116.58 &   56276.75 &   56 &  127 &  654 &    1 \\
 21 & 6d2.(3F).7p        &  4G*  & 7/2  &   32957.43 &   34435.90 &   35 &   29 &   11 &  214 \\
 22 & 6d2.(1G).7p        &  *    & 7/2  &   33902.08 &   33491.25 &   62 &   78 &   18 &   41 \\
\end{tabular}			
\end{ruledtabular}
\end{table*}

The individual terms in the sum (\ref{e:R}) describe the contributions of different final electronic states to the spectrum of emitted photons. The photon frequencies are given by (\ref{e:wf}), while the values of $\tilde{\beta}_f$ represent the relative radiation rates  of the corresponding spectral lines. The frequencies are determined very accurately because all quantities entering (\ref{e:wf}) are known experimentally. The radiation rates, on the other hand, are calculated theoretically and should therefore be regarded as estimates.

Our present calculations differ from those in Ref.~\cite{Thii} in two respects. First, we include both magnetic-dipole and electric-quadrupole hyperfine matrix elements, whereas only magnetic-dipole hyperfine matrix elements were included in the previous work. Second, we use experimental energies for the final electronic states. 
The latter choice also restricts the summation over final states to those for which experimental data are available and can be reliably assigned to the calculated energy levels.

The differences in the approaches are dictated by the different objectives of the two works. Ref.~\cite{Thii} focused on calculating the values of $R$ to determine whether the EB process could explain the existing experimental data on the lifetime of the nuclear isomeric state. The use of theoretical energies was necessary to ensure completeness of the summation in Eq.~(\ref{e:R}).

The focus of the present work is on the spectrum of emitted photons. This spectrum is determined by the individual contributions to the summation, ($\tilde{\beta}_f$). The use of experimental energies and the inclusion of electric-quadrupole hyperfine matrix elements improve the accuracy of the calculated $\tilde{\beta}_f$ values. At the same time, the values of $R$ may be underestimated because the summation is restricted to a limited set of final states. The values of $R$ obtained using the different approaches are compared in Table~\ref{t:R}.

The results of our calculations are presented in Table~\ref{t:phot32} for $J_n=3/2$ and \ref{t:phot52} for $J_n=5/2$.
The experimental data for the final states are taken from the NIST database~\cite{NIST}.
Only relatively strong spectral lines are presented. The selection criterion is that the average value of $\tilde\beta_f$, taken over all considered assignments of the resonant state, exceeds $0.01R$.
The values of the total angular momentum $J_f$ for final states ranges from 1/2 to 5/2 for $J_n=3/2$ and from 3/2 to 7/2 for $J_n=5/2$ due to selection rules for the electric dipole operator (E1). 
 
The photon frequencies corresponding to a given final electronic state are independent of the assignment of the resonant intermediate state, since they are determined by Eq. (2). However, the selection rules allow different sets of final states for \(J_n=3/2\) and \(J_n=5/2\). Consequently, the two tables contain many common photon frequencies, but their lists of lines are not identical. The remaining differences also reflect the fact that only relatively strong lines are included.

\section{Conclusion}

We have studied the spectrum of photons emitted in the electron-bridge-assisted decay of the $^{229}\mathrm{Th}$ nuclear isomer in the Th~II ion. Using the recently measured isomer lifetime in Th~II and two available estimates of the nuclear half-life in the absence of electronic effects, we have constrained the possible assignments of the experimentally observed resonant electronic state.

Comparison with the experimental enhancement factor $R$ identifies six candidate assignments among the calculated states with $J_n=3/2$ and $5/2$. Additional calculations for states with $J_n=7/2$ give enhancement factors well below the experimental range, allowing us to exclude this possibility. We therefore conclude that the resonant state most likely has $J_n=3/2$ or $5/2$.

For these two possibilities, we have calculated the spectrum of photons emitted in the EB-assisted nuclear decay. The photon frequencies are determined using the experimental nuclear transition frequency and experimental energies of the final electronic states, while the relative radiation rates are obtained from the calculated electronic transition amplitudes. The resulting spectra provide predictions that can be used to identify the EB-assisted decay experimentally and to distinguish between the possible assignments of the resonant state.

\textit{Acknowledgments.} -- This work  was supported by the Australian Research Council Grant No.\ DP230101058.
We are grateful to Yudai Shigekawa and  Atsushi Yamaguchi for stimulating discussions.

\end{document}